\documentclass[conference,9pt]{IEEEtran} 
\IEEEoverridecommandlockouts
\usepackage{cite}
\usepackage{amsmath,amssymb,amsfonts}
\usepackage{graphicx}
\usepackage{textcomp}
\usepackage{xcolor}

\usepackage{enumitem}
\usepackage{booktabs}
\usepackage{array}
\usepackage{tabularx}
\usepackage[caption=false,font=footnotesize]{subfig}
\usepackage{multirow}
\usepackage[hyphens]{url}
\expandafter\def\expandafter\UrlBreaks\expandafter{\UrlBreaks\do-\do_}

\def\BibTeX{{\rm B\kern-.05em{\sc i\kern-.025em b}\kern-.08em
    T\kern-.1667em\lower.7ex\hbox{E}\kern-.125emX}}
\begin{document}

\title{HeteroLLM: Efficient Deployment Framework for Fine-grained Disaggregated LLM Inference}

\author{\IEEEauthorblockN{Zifan He\IEEEauthorrefmark{1},
Rui Ma\IEEEauthorrefmark{2},
Yang Wang\IEEEauthorrefmark{2},
David Sun\IEEEauthorrefmark{1}, and
Jason Cong\IEEEauthorrefmark{1}}
\IEEEauthorblockA{\IEEEauthorrefmark{1}University of California, Los Angeles \qquad
\IEEEauthorrefmark{2}Microsoft Research\\
Email: \{zifanhe1202, dsun024\}@g.ucla.edu, cong@cs.ucla.edu, \{mrui, Yang.Wang92\}@microsoft.com}}

\maketitle

\begin{abstract}
Long-context reasoning in agentic LLM workloads has driven the memory processing techniques such as sparse attention and retrieval-augmented generation (RAG). These advances introduce computational heterogeneity across fine-grained sub-computations. Concurrently, emerging hardware trends promote disaggregation between dense, compute-centric hardware (e.g., GPUs) and dataflow, SRAM-centric hardware (e.g., FPGAs), motivating fine-grained disaggregated inference beyond the prefill-decode separation. Prior work demonstrates the potential of this paradigm, but relies on manual deployment for specific models and devices, which requires thousands of lines of device-specific code, is hard to integrate into LLM serving frameworks, and does not extend to emerging hardware. We present HeteroLLM, a framework that reduces the engineering effort of fine-grained disaggregation and generalizes it across heterogeneous systems while maintaining or improving performance. HeteroLLM introduces (1) a Memory Processing Pipeline (MPP) programming interface to define disaggregation, with three Python APIs for integration into existing frameworks such as vLLM, (2) a modeling- and profiling-guided explorer that reduces unnecessary development while ensuring optimal mapping on real systems, and (3) a unified runtime that dynamically schedules across devices. We evaluate HeteroLLM on platforms with three levels of integration: a PCIe-connected AMD MI210 + U55C FPGA system, ethernet connected AWS EC2 G6E + F2 system, and the AWS Trainium heterogeneous ASIC. Compared to prior manual deployment with limited platform support, HeteroLLM reduces deployment effort with $3.5\!\sim\!63\times$ fewer lines of code while still maintaining or improving the speed by 3\% on average. Over GPU-centric baselines, it achieves up to $1.66\times$ speedup and $1.17\!\sim\!2.70\times$ energy reduction on GPU-FPGA system, up to $2.5\times$ speedup on G6E+F2, and up to $1.14\times$ speedup on the AWS Trainium.
\end{abstract}

\section{Introduction} \label{sec:intro}

Large Language Models (LLMs) have evolved from question answering~\cite{rajpurkar2018know, wang2024mmlu} to coding agents~\cite{sapkota2025vibe, sohrabizadeh2025nemotron} and autonomous research~\cite{du2025deepresearch, lu2024ai}, pushing context lengths to the million-token regime~\cite{kuratov2024babilong, bai2025longbench} and making inference efficiency a first-order concern. Prior roofline analyses~\cite{chen2024understanding, yuan2024llm} reveal a fundamental \textit{computational heterogeneity} in LLMs: prefill is compute-bound and favors \textit{dense, compute-centric} units, while decode is memory-bound and benefits from \textit{dataflow, SRAM-centric} units, which motivates disaggregated inference~\cite{zhong2024distserve, yang2024glitches}. Industry trends reflect this direction, increasingly coupling GPUs with specialized dataflow accelerators featuring large on-chip SRAM capacity and bandwidth: NVIDIA's Vera Rubin platform pairs Rubin GPUs with Groq LPUs for low-latency decoding~\cite{nvidia_gtc2026_groq_lpu}, AWS and Cerebras combine Trainium with the Cerebras Wafer-Scale Engine (WSE) for prefill-decode disaggregated inference~\cite{aws_cerebras_disaggregated_inference_2026}, and Amazon Trainium~\cite{aws_trainium2_arch} and Google TPUs~\cite{jouppi2023tpuv4} place dense and dataflow engines in the same package. Together, these systems mark a shift from monolithic GPU inference toward hardware-specialized deployment across emerging AI accelerators, underscoring the need for a systematic programming and mapping methodology.

Beyond prefill and decode, modern techniques, including sparse attention~\cite{beltagy2020longformer, kitaev2020reformer, yuan2025native}, RAG~\cite{lewis2020retrieval, jiang2023active}, and recurrent/hybrid models~\cite{gu2024mamba, behrouz2024titans, he2025hmt, qwen3.5}, introduce additional \textit{computational heterogeneity} among \textit{finer-grained sub-computations} in LLMs, including attention, feedforward layers, KV-cache management, and database retrieval. This heterogeneity is not limited to compute-bound versus memory-bound behavior; it also extends to memory-access patterns and data dependencies. For instance, sparse attention exhibits irregular data access and data-dependent top-$k$ search, favoring \textit{dataflow, SRAM-centric units}, whereas linear projections remain regular and suitable for \textit{dense, compute-centric units}.

This motivates a new inference paradigm: \textbf{fine-grained disaggregated LLM inference}. Recent work \cite{he2026understand} demonstrates an LLM efficiency improvement using this paradigm by decomposing LLMs into a memory processing pipeline and offloading different stages to the most suitable devices. However, it deploys each method manually on a single GPU-FPGA system, which leaves three gaps in engineering effort, integration, and generalizability before this paradigm becomes widely adoptable (Table~\ref{tab:compare}):
\begin{itemize}[wide=0pt]
\item \textbf{Engineering effort.} Developers partition each method by hand, write kernels for every device in its own programming model and runtime, and manage cross-device buffers and communication.
\item \textbf{Integration.} Each design carries its own runtime control, without a common interface for integration into existing LLM serving frameworks.
\item \textbf{Generalizability.} The designs are limited to specific models and devices, hindering extensibility to emerging hardware and new long-context LLMs.
\end{itemize}

\begin{table}[t]
\centering
\scriptsize
\caption{HeteroLLM vs. manual fine-grained disaggregation \cite{he2026understand}. Design time is estimated at 8 hours per FPGA kernel design.}
\label{tab:compare}
\setlength{\tabcolsep}{3pt}
\begin{tabular}{@{}l >{\raggedright\arraybackslash}p{1.0in} >{\raggedright\arraybackslash}p{1.52in}@{}}
\toprule
 & \textbf{Manual \cite{he2026understand}} & \textbf{HeteroLLM} \\
\midrule
Lines of code & $1.8\!\sim\!3.5$K per method & $30\!\sim\!510$ ($3.5\!\sim\!63\times$ fewer) \\
Design time & $\sim$32 h per deployment & $8\!\sim\!16$ h ($50\!\sim\!75\%$ fewer) \\
Integration & Manually write kernels and communications & Wrapped with Pythonic interface \\
Generalizability & GPU-FPGA only & Across interconnects (Ethernet, PCIe, on-chip) and devices (GPU-FPGA, Trainium) \\
\bottomrule
\end{tabular}
\end{table}

Closing these gaps raises a key question: \textit{How should LLMs be disaggregated, mapped, and deployed across dense and dataflow devices to exploit the computational heterogeneity among finer-grained sub-computations?} This can be addressed by three requirements:
\begin{itemize}[wide=0pt]
\item \textbf{Specification of disaggregation of operations (R1).} We need an abstraction that supports the disaggregation and mapping of operations in LLMs on heterogeneous systems, serving as the infrastructure that enables exploration and runtime management.

\item \textbf{Automated exploration of computation and data mapping (R2).} Given the partitioned sub-computations, this task searches for an optimal deployment and mapping of data to dense, compute-centric units or dataflow, SRAM-centric units to minimize latency.

\item \textbf{Runtime scheduling for real-system deployment (R3).} The optimal deployment strategy depends on user requests and system configurations at runtime. Thus, the deployment must adapt to them.
\end{itemize}
Prior works \cite{10.1145/3731569.3764843, liu2025cxl, jiang2023chameleon, he2026understand} focus only on specific disaggregation configurations. A general, systematic approach to meet these three requirements is still absent.

\begin{figure*}[t]
    \centering
    \includegraphics[width=\textwidth]{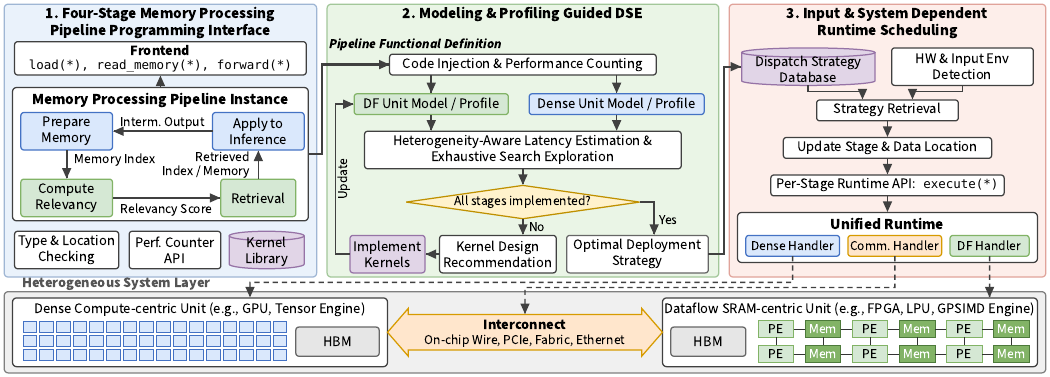}
        \caption{Framework overview of HeteroLLM: (1) HeteroLLM utilizes the four-stage Memory Processing Pipeline (MPP) interface to define disaggregation granularity. (2) The design-space exploration combines roofline modeling with real-system profiling and iteratively refines the deployment strategy. (3) HeteroLLM dynamically dispatches kernels to appropriate devices based on input and hardware configurations, with a unified runtime that handles execution and cross-device communication.}
    \label{fig:heteromem}
\end{figure*}

In this work, we propose \textbf{HeteroLLM}, a framework for efficiently deploying fine-grained disaggregated LLM inference on general heterogeneous systems with dense and dataflow units connected through available interconnects (Figure~\ref{fig:heteromem}). With a Pythonic deployment interface for convenient integration, it satisfies the three requirements:

\begin{itemize}[wide=0pt]
\item \textbf{Four-stage Memory Processing Pipeline Interface for Fine-grained Disaggregation}:
HeteroLLM abstracts LLMs with a four-stage \textbf{Memory Processing Pipeline (MPP)} interface: \textit{Prepare Memory}, \textit{Compute Relevancy}, \textit{Retrieval}, and \textit{Apply to Inference}. Beyond the concept defined in \cite{he2026understand}, users can define the MPP at arbitrary disaggregation granularity (at the operator level in sparse attention or at the module level between attention and feedforward) and add custom stages. A \textit{location} attribute expresses the device on which each stage is deployed, and the type and location checking serves as a vehicle for verification in exploration and runtime scheduling. This addresses \textbf{R1}.

\item \textbf{Modeling and Profiling Guided Design Space Exploration}:
HeteroLLM conducts early end-to-end performance analysis via per-stage roofline modeling that captures on-chip and off-chip memory resources, cross-device communication, kernel launch, and hardware constraints. This yields relative performance comparisons between devices and an initial mapping that reduces unnecessary development before a single accelerator kernel is written, and is further refined with empirical profiling to converge to an optimal real-system deployment to address \textbf{R2}.

\item \textbf{Runtime Scheduling for Efficient Real-System Deployment}:
HeteroLLM targets real-system deployment rather than simulated DSE alone. To support \textbf{R3}, HeteroLLM retrieves the deployment strategy at inference time based on the detected user request and system configuration, and dispatches each stage to the best-suited device through a unified runtime interface that handles execution and communication, allowing a single deployment to track the optimal mapping as sequence length, batch size, or hardware changes.
\end{itemize}

We demonstrate HeteroLLM on three levels of integration: a PCIe-connected AMD MI210 GPU + Alveo U55C FPGA system, Ethernet-connected AWS EC2 G6E and F2 instances, and the on-chip dense and GPSIMD engines of AWS Trainium, onto which we map
the Engram~\cite{cheng2026engram} memory module of DeepSeek-V4.1-Flash~\cite{deepseek2026v41flash}.
Compared with the manual deployment \cite{he2026understand}, HeteroLLM:
\begin{itemize}[wide=0pt]
\item \textbf{reduces engineering effort} with $3.5\!\sim\!63\times$ fewer lines of code and $50\!\sim\!75\%$ fewer FPGA stage designs;
\item \textbf{eases integration} into existing Python-based LLM serving frameworks through a Pythonic deployment interface, preserving compatibility with the original model code;
\item \textbf{generalizes} beyond the GPU-FPGA system, with up to $2.5\times$ speedup on G6E+F2, and up to $1.14\times$ module speedup (up to $4.95\times$ on retrieval) on Trainium;
\item \textbf{maintains or improves performance}, with 3\% further speedup on average over the manual deployment, and $1.13\!\sim\!1.66\times$ geomean speedup and $1.17\!\sim\!2.70\times$ geomean energy reduction over GPU-centric baselines across ten long-context LLM inference methods.
\end{itemize}

\section{Background and Motivation}

\subsection{Disaggregated LLM Inference}

Autoregressive LLM inference consists of two phases~\cite{chen2024understanding}: a \textit{prefill} phase that processes all input tokens in parallel to produce the first output token, and a \textit{decode} phase that generates tokens sequentially, with each step depending on previously generated tokens. Existing LLM serving frameworks, such as vLLM~\cite{kwon2023efficient} and SGLang~\cite{zheng2024sglang}, primarily target homogeneous execution and run both prefill and decode on the same GPUs.

The intrinsic heterogeneity between prefill and decode motivates disaggregated LLM inference, which maps different computations to specialized kernels or system components. A common approach is prefill-decode disaggregation: DistServe~\cite{zhong2024distserve} designs dedicated kernels for the two phases, while GLITCHES~\cite{yang2024glitches} further exploits system-level heterogeneity by executing the compute-bound prefill and the memory-bound decode on different platforms. More fine-grained disaggregation has also been explored. Step-3~\cite{wang2025step} proposes attention-FFN disaggregation with specialized kernels, and KTransformers~\cite{10.1145/3731569.3764843} extends this paradigm to heterogeneous systems by decoupling attention and FFN execution across CPUs and GPUs.

Recent hardware trends in industry similarly point toward disaggregated LLM inference. NVIDIA's Vera Rubin platform couples GPUs with Groq LPUs for low-latency decoding: each LPU provides $\sim$500~MB of on-chip SRAM and up to 150~TB/s of bandwidth, scaling to 256-chip systems that deliver thousands of tokens per second and up to $10\times$ lower cost than GPU-centric baselines~\cite{nvidia_gtc2026_groq_lpu}. Concurrently, AWS and Cerebras propose fully disaggregated deployments that separate compute-bound prefill on Trainium from memory-bound decode on the CS-3 Wafer-Scale Engine (WSE), which features 44~GB of on-chip SRAM and 21~PB/s of bandwidth, achieving orders-of-magnitude higher effective bandwidth and high token throughput over a high-speed interconnect~\cite{aws_cerebras_disaggregated_inference_2026}. Together, these systems reflect a shift from monolithic GPU inference to hardware-specialized deployment matched to the computational properties of different stages.

\subsection{Efficient LLM Inference Algorithms}

Modern long-context LLM inference relies on three major algorithmic families, each introducing distinct computation and memory-access patterns:
\begin{itemize}[wide=0pt]
    \item \textbf{Sparse Attention} reduces the compute and memory complexity of attention blocks by evaluating only a subset of attention scores. Initially introduced with static sparse patterns in Longformer~\cite{beltagy2020longformer}, recent methods~\cite{liu2025deepseek, yang2025lserve, yuan2025native} adopt dynamic sparse attention whose sparsity pattern adapts to the input and newly generated tokens to preserve generation quality.
    \item \textbf{Retrieval-Augmented Generation (RAG)}~\cite{lewis2020retrieval} retrieves relevant documents from an external database into the model context. While standard RAG retrieves once per query, later methods~\cite{su2024dragin, yu2024auto} employ richer heuristics or trigger retrieval dynamically when the model is uncertain about the next token.
    \item \textbf{Recurrent Models} process long inputs by chunking them into segments and maintaining a recurrent state or memory across chunks, reducing KV-cache memory complexity from linear to constant or sublinear. This state can be stored as text~\cite{yu2025memagent} or embeddings~\cite{behrouz2024titans, gu2024mamba, he2025hmt}. Modern hybrid LLMs~\cite{qwen3.5} combine recurrent modules with standard attention layers~\cite{vaswani2017attention} to achieve long-context scalability while retaining exact recall in selected layers.
\end{itemize}

\subsection{Limitations of Existing LLM Disaggregation}

The disaggregation above is limited to coarse-grained partitioning that keeps modules such as attention and MoE on the same device. However, sparse attention, RAG, and recurrent models introduce more heterogeneity within the module, extending beyond compute-bound versus memory-bound distinctions. In DeepSeek Sparse Attention (DSA)~\cite{liu2025deepseek}, linear projections and attention operations exhibit regular, input-independent data access, whereas top-$k$ selection has irregular memory access and data-dependent control flow, making it inefficient on GPUs even with optimized kernels~\cite{wang2025tilelang}. Prior work~\cite{he2026understand} thus offloads such irregular stages to an FPGA with the MPP abstraction, demonstrating the potential of finer-grained disaggregated LLM inference.

However, prior works~\cite{10.1145/3731569.3764843, he2026understand} remain limited to specific models and devices, hindering extensibility to emerging hardware and LLMs. To enable broader adoption of fine-grained disaggregated inference, a unified and automated framework, analogous to homogeneous serving frameworks such as vLLM~\cite{kwon2023efficient} and SGLang~\cite{zheng2024sglang}, is required. Such a framework must provide a user-friendly interface for integration and development along with deployment support for disaggregation granularity selection, kernel and data mapping, and runtime scheduling across system and input configurations. 

\subsection{Modeling the Memory Processing Pipeline (MPP) in LLMs} \label{sec:mpp}

\begin{figure}[t]
    \centering
    \includegraphics[width=\linewidth]{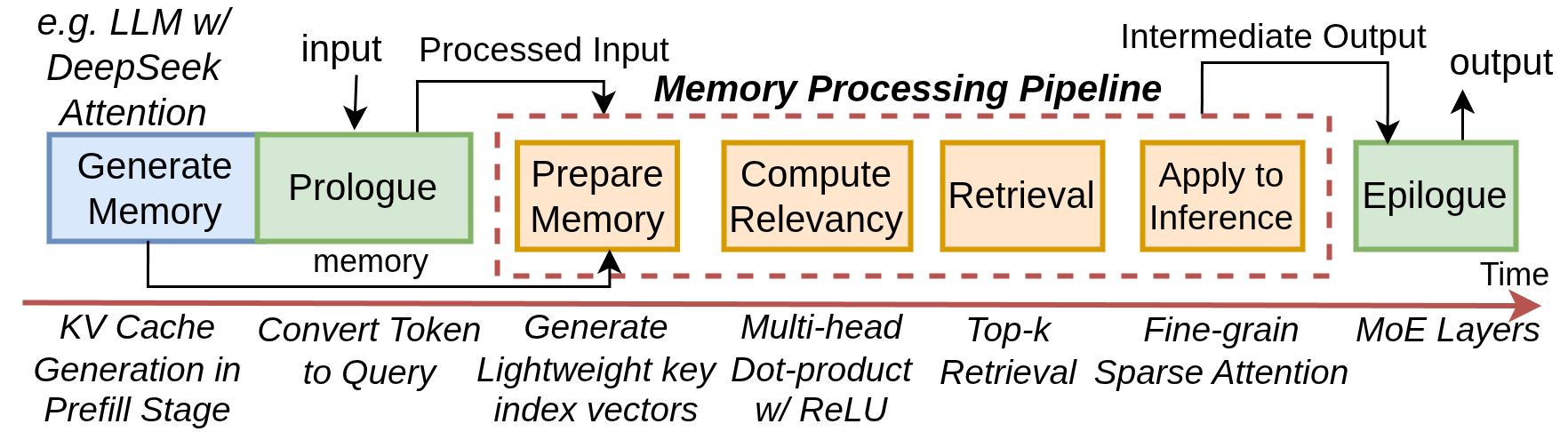}
    \caption{Timeline of an LLM with an inference optimization (e.g., DSA). After generating memory and processing the input in the prologue, the LLM executes the four-stage MPP and applies its intermediate output to generate the next token in the epilogue.}
    \label{fig:mpp_timeline}
\end{figure}

Despite differences across sparse attention, RAG, and recurrent models, we can abstract these algorithmic optimizations into a four-stage memory processing pipeline: \textit{Prepare Memory}, \textit{Compute Relevancy}, \textit{Retrieval}, and \textit{Apply to Inference} \cite{he2026understand}. We use LLM inference with DeepSeek Sparse Attention (DSA)~\cite{liu2025deepseek} as an illustrative example. As shown in Figure~\ref{fig:mpp_timeline}, standard LLMs generate memory (e.g., the KV cache produced during the prefill stage) for later use. At the beginning of token generation, the LLM executes a prologue to process input tokens (e.g., converting them into query embeddings). The processed input and memory then enter the MPP, whose intermediate output feeds the epilogue (e.g., FFN layers) to produce the output token:

\begin{itemize}[wide=0pt]
    \item \textbf{Prepare Memory.} Memory is transformed into memory indices for fast search. In DSA, the LLM prepares memory by generating lightweight key index vectors through linear projections and rotary positional embeddings (RoPE).
    \item \textbf{Compute Relevancy.} The LLM then evaluates the relevance between the processed memory and the current query using similarity computations. In DSA, a multi-headed dot product with ReLU is used as the scoring function.
    \item \textbf{Retrieval.} Based on relevance scores, the model selects a subset of memory through top-$k$ selection, thresholding, or linear combinations. In DSA, the top 2048 tokens are retrieved for attention computation.
    \item \textbf{Apply to Inference.} The retrieved memory is incorporated into downstream computation, such as fine-grained sparse attention with a multi-head latent attention (MLA) block in DeepSeek-V3.2~\cite{liu2025deepseek}.
\end{itemize}

\begin{figure*}[t]
    \centering
    \includegraphics[width=\textwidth]{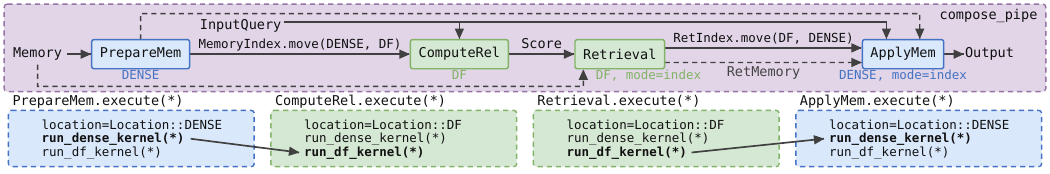}
    \caption{Programming Model of HeteroLLM. Each stage enforces its input and output data types. For \texttt{Retrieval} and \texttt{ApplyMem}, users can choose whether to deliver the retrieved index or retrieved memory using \texttt{mode}. Each stage has an \texttt{execute} function that wraps kernels for each device and dispatches based on the location attribute.}
    \label{fig:program_model}
\end{figure*}

\section{HeteroLLM Overview}

As shown in Figure~\ref{fig:heteromem}, HeteroLLM targets a system with a host CPU orchestrating two categories of units connected through on-chip wires, PCIe, or Ethernet: \textbf{dense, compute-centric units} (e.g., GPUs or Tensor engines) optimized for compute throughput, and \textbf{dataflow, SRAM-centric units} (e.g., FPGAs, LPUs, wafer-scale engines, or GPSIMD engines) optimized for flexible data movement. It exposes a Pythonic deployment interface (\texttt{load}, \texttt{read\_memory}, \texttt{forward}) for LLM developers to load kernels, read data, and execute the pipeline, making it convenient to integrate into existing serving frameworks (Section~\ref{sec:deploy}). Its backend comprises (1) the MPP development interface (Section~\ref{sec:frontend}), (2) a modeling- and profiling-guided explorer (Section~\ref{sec:dse}), and (3) an input- and system-aware runtime scheduler with a unified per-device execution interface (Section~\ref{sec:runtime}).

\section{Deployment and Development Interface} \label{sec:frontend}

\begin{figure}[t]
    \centering
    \includegraphics[width=\linewidth]{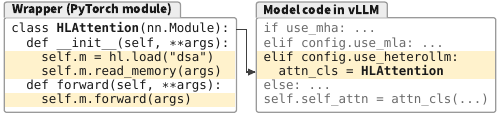}
    \caption{Example integration of HeteroLLM into an existing LLM serving framework (e.g., vLLM) with the deployment interface and a PyTorch module as the wrapper. Highlighted lines are the only code that involves HeteroLLM.}
    \label{fig:hm_vllm}
\end{figure}

\subsection{Usage Flow and Deployment Interface} \label{sec:deploy}

To deploy an MPP, developers provide (1) its MPP definition, i.e., the pipeline stages with kernels written in the native kernel language of each device or taken from the HeteroLLM kernel library (Section~\ref{sec:pm}), and (2) the hardware parameters of the target system (e.g., compute throughput and memory bandwidth of each device and interconnect). The explorer (Section~\ref{sec:dse}) derives the optimal deployment strategies and stores them in the dispatch strategy database, and the runtime (Section~\ref{sec:runtime}) dispatches stages accordingly during inference. The serving framework only interacts with the deployment interface (Table~\ref{tab:heteromem_api}).

Our Pythonic deployment interface allows users to deploy disaggregated inference on heterogeneous systems as if programming a monolithic device, facilitating integration into existing LLM serving frameworks such as vLLM~\cite{kwon2023efficient} as an add-on. As illustrated in Figure~\ref{fig:hm_vllm}, to instantiate a DSA module in HeteroLLM, users first call \verb|load(*)| to initialize the target method, setting up devices and communication channels across the heterogeneous system. Next, \verb|read_memory(*)| preprocesses static data (e.g., indexing vectors) into hardware-friendly formats and places it in device memory (e.g., HBM). During inference, the model invokes \verb|forward(*)| through the standard attention interface, transparently executing the disaggregated pipeline while preserving compatibility with the original model code.

\begin{table*}[t]
\centering
\caption{Deployment and Development Interfaces of HeteroLLM.}
\label{tab:heteromem_api}
\scriptsize
\setlength{\tabcolsep}{4pt}
\begin{tabularx}{\textwidth}{@{} >{\raggedright\arraybackslash}p{1.55in} >{\raggedright\arraybackslash}X >{\raggedright\arraybackslash}p{1.25in} >{\raggedright\arraybackslash}X @{}}
\toprule
\multicolumn{4}{@{}l@{}}{\textbf{Deployment Interface} (Python-based for integration; used to deploy an existing pipeline directly)} \\
\midrule
\texttt{import heterollm as hl} & Import the HeteroLLM runtime library. & \texttt{m = hl.load("dsa")} & Load a predefined pipeline instance. \\
\texttt{m.read\_memory(c\_kv)} & Load external memory into the pipeline. & \texttt{m.forward((c\_q,k\_r))} & Execute the pipeline. \\
\midrule
\multicolumn{4}{@{}l@{}}{\textbf{Development Interface} (C++-based for static/dynamic type checking and low-level control)} \\
\midrule
\textbf{Pipeline Stages} & \textbf{Description} & \textbf{Pipeline Data Types} & \textbf{Description} \\
\cmidrule(r){1-2}\cmidrule(l){3-4}
\texttt{PrepareMem<Memory,\allowbreak\ MemoryIndex>} & Prepare Memory: generate memory index from memory for fast search. & \texttt{Memory<T>} & Memory generated by the LLM (e.g., the KV cache). \\
\texttt{ComputeRel<MemoryIndex,\allowbreak\ InputQuery, Score>} & Compute Relevancy: compute relevancy score between input queries and memory entries. & \texttt{MemoryIndex<T>} & Search index over memory (e.g., lightweight key indexing vectors). \\
\texttt{Retrieval<Score, Memory,\allowbreak\ RetIndex, RetMemory, mode>} & Retrieval: extract relevant memory entries or their indices. & \texttt{InputQuery<T>} & Input/query used to compute relevancy scores and pipeline outputs. \\
\texttt{ApplyMem<Memory, RetIndex,\allowbreak\ RetMemory, InputQuery, Output, mode>} & Apply to Inference: compute output using retrieved memory (\texttt{mode=memory}) or indices (\texttt{mode=index}). & \texttt{Score<T>} & Relevancy score between input query and memory entries. \\
\texttt{BaseStage} & Base class of all four stages; users can derive custom stages from it. & \texttt{RetIndex<int>} & Indices of selected memory entries (used when \texttt{RetMemory} is not used). \\
\texttt{compose\_pipe([Stage1, ...])} & Compose the memory processing pipeline instance. & \texttt{RetMemory<T>} & Selected memory entries (used when \texttt{RetIndex} is not used). \\
 & & \texttt{Output<T>} & Output produced by the pipeline. \\
\midrule
\textbf{Data Movement} & \textbf{Description} & \textbf{Device Location} & \textbf{Description} \\
\cmidrule(r){1-2}\cmidrule(l){3-4}
\texttt{DT.copy(src, dst)} & Copy data from \texttt{src} to \texttt{dst} device. & \texttt{enum Location \{DF, DENSE\}} & Device where a data object or stage is deployed. \\
\texttt{DT.move(src, dst)} & Move data from \texttt{src} to \texttt{dst} device. & \texttt{ST.set\_device(dev)} & Assign a pipeline stage to a target device. \\
\bottomrule
\end{tabularx}
\end{table*}

\subsection{Programming Model} \label{sec:pm}

To disaggregate computations in LLMs, HeteroLLM first determines the subset of operations to accelerate and the granularity of disaggregation. As shown in Table~\ref{tab:heteromem_api} and Figure~\ref{fig:program_model}, we model the sub-computations of LLMs as four stage classes, \texttt{PrepareMem}, \texttt{ComputeRel}, \texttt{Retrieval}, and \texttt{ApplyMem}, one per MPP stage. We adopt this abstraction for two reasons. First, \textbf{modern LLMs have features designed for memory processing}: prior studies~\cite{ji2024linking} show that decoder-only Transformers implement memory-like operations, where attention heads exhibit context-dependent retrieval analogous to human episodic memory while feedforward layers consolidate information into stable representations. Furthermore, recent surveys interpret long-context LLM techniques through the lens of memory systems, formalizing LLM inference as retaining, organizing, and retrieving information during decoding across memory stored as embeddings, text, or model parameters~\cite{wu2025human}. Second, \textbf{the MPP effectively characterizes the heterogeneity of LLM computations}: different stages exhibit distinct operational intensity, memory access patterns, and data dependencies stemming from their functional roles. Stages that construct or consume representations (\texttt{PrepareMem}, \texttt{ApplyMem}) are dominated by dense, regular operations on fixed-shape tensors, whereas stages that evaluate and filter memory (\texttt{ComputeRel}, \texttt{Retrieval}) process large candidate sets with memory-bound, irregular, and data-dependent control flow.

The programming model enforces structured communication across stages following the data-transfer patterns observed across LLM inference methods: each stage exposes predefined input and output data types. \texttt{Memory} holds the bootstrapping data (e.g., the KV cache), \texttt{InputQuery} the data used to compute relevancy, \texttt{MemoryIndex} the memory-search indices, \texttt{Score} the memory-importance values, \texttt{RetIndex} and \texttt{RetMemory} the selected indices and entries, and \texttt{Output} the pipeline result. This strict typing provides a clear semantic abstraction for understanding pipeline behavior, detects data-formatting and communication errors early, and improves portability so that kernels can be reused across pipeline instances adhering to consistent stage interfaces. A \verb|mode| attribute (\verb|index| or \verb|memory|) controls whether \texttt{Retrieval} passes retrieved indices or retrieved memory to \texttt{ApplyMem}, supporting both index-based retrieval and direct memory propagation in recurrent or hybrid architectures.

We map the sub-computations of LLMs to the stage classes based on their functional roles, following the DSA stage assignment introduced in Section~\ref{sec:mpp}. The MPP also extends naturally to coarser granularity: in attention-feedforward disaggregation, layer normalization maps to \textit{Prepare Memory}, attention to \textit{Compute Relevancy}, value projections to \textit{Retrieval}, and feedforward layers to \textit{Apply to Inference}. For flexibility, users can derive custom stages from \texttt{BaseStage} to connect multiple MPPs for computations that do not semantically map to any MPP stage; these stages also define intermediate data types derived over the base API abstractions (Table~\ref{tab:heteromem_api}). The modular pipeline enables flexible substitution of stage implementations (e.g., replacing \texttt{TopkRetrieval} with threshold-based retrieval) and DSE-guided fusion of adjacent stages (e.g., \texttt{ComputeRel} and \texttt{Retrieval}) into a single stage to reduce communication overhead and improve execution efficiency.

\subsection{Type and Location Checking for Disaggregation} \label{sec:checking}

\begin{figure}[t]
    \centering
    \includegraphics[width=0.9\linewidth]{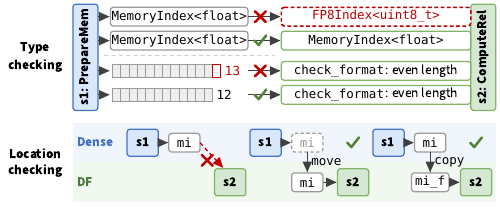}
    \caption{Type and location checking. Top: stage \texttt{s2} rejects an input with a mismatched data type at compile time, and \texttt{check\_format} rejects an odd-length \texttt{MemoryIndex} at runtime. Bottom: \texttt{s2} on the dataflow (DF) unit cannot consume \texttt{mi} on the dense unit unless \texttt{mi} is explicitly moved or copied.}
    \label{fig:checking}
\end{figure}

HeteroLLM adopts a strongly typed design for both pipeline stages and data objects to ensure that computation and data movement are verified under predefined semantics. Data objects may share the same underlying representation but encode distinct meanings: \texttt{Memory} and \texttt{MemoryIndex} can both be floating-point matrices, yet the former denotes latent KV embeddings and the latter indexing vectors, so they cannot be used interchangeably. This strict typing enforces semantic correctness while simplifying composition: stages are self-contained, enabling developers to integrate multiple memory processing methods by adhering to declared data types and communication constraints without needing knowledge of internal implementations. Type safety is enforced through both static and dynamic checking mechanisms (Figure~\ref{fig:checking}). At compile time, the native type system of the compiler together with static assertions prevents mismatched types across pipeline stages. At runtime, each stage invokes \verb|check_format(*)| to validate data-dependent constraints (such as tensor shape parity) that cannot be determined statically, ensuring that inputs satisfy required structural and semantic assumptions before execution.

\begin{figure*}[t]
    \centering
    \includegraphics[width=\textwidth]{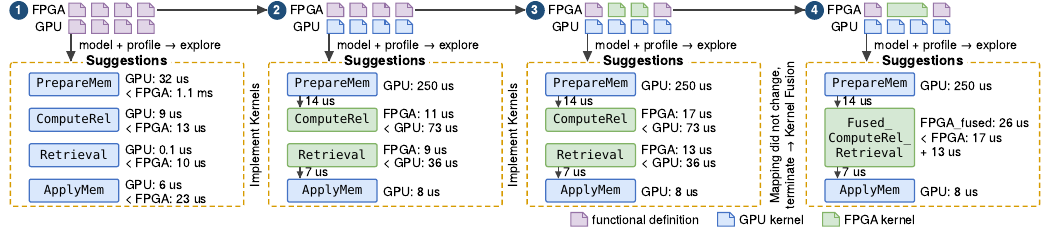}
        \caption{Iterative exploration with combined modeling and profiling for DSA on a GPU-FPGA system. HeteroLLM first searches for the optimal mapping with roofline models built from the functional definitions and hardware configurations. As the user implements the suggested kernels, the models are replaced by real-system profiling, and HeteroLLM explores kernel fusion once the mapping converges.}
    \label{fig:dse}
\end{figure*}

Each stage and data object carries a \texttt{location} attribute indicating its device placement. It provides a unified mechanism for mapping kernels and data and lets developers and the explorer (Section~\ref{sec:dse}) reason about spatial relationships between stages and data for accurate performance modeling. During execution, kernels are dispatched based on \texttt{location}, and outputs inherit the producer's placement unless they are explicitly transferred via \texttt{move} or \texttt{copy}. HeteroLLM further enforces \textit{location checking} to ensure data locality: if a stage produces data on a dense device but the next stage executes on a dataflow device, pipeline construction fails unless the data is explicitly transferred (Figure~\ref{fig:checking}). \texttt{move} migrates data across devices while releasing the source copy, whereas \texttt{copy} replicates the data for reuse. In practice, \texttt{copy} is useful when subsequent stages on the same device reuse the data, while \texttt{move} frees device memory for incoming data from other stages. These primitives form the basis for modeling communication.

\section{Modeling and Profiling Guided DSE} \label{sec:dse}

With the disaggregation granularity defined by the programming model, HeteroLLM explores the optimal mapping of stages and data to each device. To support general heterogeneous systems with diverse devices, HeteroLLM provides high-level, architecture-agnostic modeling for early-stage exploration and progressively refines the deployment strategy by integrating real-system profiling results.

\subsection{Performance Counting and Modeling}

HeteroLLM first estimates the latency of each MPP stage on each device with a modified roofline model \cite{williams2009roofline} that considers both the on-chip and off-chip memory. Each stage can be decomposed into multiple sets of operations with different compute precisions and memory-bandwidth requirements. For a pipeline stage $s$ on target device $d$, we categorize operations by arithmetic precision into sets $O_s=\{o_1,\dots,o_n\}$. We assume that operations in $o_i$ incur $B^{sram}_i$ bytes of memory access that remain on-chip between executions, $B^{off}_i$ bytes of off-chip memory access, and $F_i$ arithmetic operations at precision $p_i$. $B^{sram}_i$ must be smaller than the on-chip memory capacity of $d$. Let $\Pi_d(p_i)$ denote the peak compute throughput in ops per cycle, $\beta^d_{sram}$ and $\beta^d_{off}$ be the average on-chip and off-chip memory bandwidths, and $F$ be the operating frequency. The latency of executing all operations in $o_i$ on device $d$ can be calculated as
\begin{equation} \label{eq:lat}
T_{o_i}^d = \max \left( \tfrac{F_i}{\Pi_d(p_i)}, \, \tfrac{B^{sram}_i}{\beta^d_{sram}} + \tfrac{B^{off}_i}{\beta^d_{off}} \right)/F.
\end{equation}
Assuming maximum computation resource and memory utilization on each device, this estimated latency serves as a per-stage lower bound and can be further refined using static analysis techniques from prior works for kernel design on dataflow and dense devices~\cite{basalama2025stream, muller2021modeling}.

For hardware-dependent parameters $\Pi_d(*)$, $\beta^d_{sram}$, and $\beta^d_{off}$, HeteroLLM retrieves configurations from pre-registered device profiles based on the target platform. In contrast, application-dependent parameters ($F_i$, $B^{sram}_i$, $B^{off}_i$) are difficult to extract statically due to input-dependent control flow, variable data sizes, and external library calls. HeteroLLM thus employs \textbf{runtime performance counting}, instrumenting each stage to collect arithmetic and memory statistics. Arithmetic operations (e.g., add, multiply, $\log$, $\exp$) are counted and rescaled relative to device-specific multiply-add cost. Memory profiling assumes inputs and outputs reside in off-chip memory while intermediates use on-chip memory. Developers can further refine the profiling by annotating operation counts, precision, memory traffic, and data placement.

\subsection{Latency Estimation and Exploration}

With the performance model, HeteroLLM estimates latency and recommends stage deployments for different input environments (e.g., sequence length and batch size). The end-to-end latency combines the stage latencies from Equation~\ref{eq:lat} with cross-device data-transfer and kernel-launch overheads. For communication, we measure bandwidth as a function of data size over available interconnects (Fabric, PCIe, or Ethernet) and construct a piecewise linear function $f_{comm}$ to interpolate across data sizes. The kernel-launch latency $t^s_d$ depends on the device and whether it is being used for the first time (e.g., FPGA bitstream loading). Let $C$ be the set of cross-device communication operations used in the pipeline, with sizes $B_{c}$ for $c \in C$. The end-to-end latency of the pipeline is
\begin{equation}
    T = \sum_{s \in S} \sum_{d \in D} (t^s_d +\sum_{o \in O_s} T^d_o)\cdot \delta^s_d + \sum_{c \in C}B_c/f_{comm}(B_c)
\end{equation}
where $S$ is the set of stages in the pipeline, $D$ is the set of devices, and $\delta^s_d$ is 1 if stage $s$ is deployed on device $d$.


\noindent\textbf{Optimization Problem.}
HeteroLLM formulates the optimal stage and data mapping as a latency minimization problem over (1) the stage-to-device assignment variables $\delta^s_d$; (2) the cross-device communication set $C$, which determines data movement (move, copy, or no operation) between stages; and (3) the locations of \texttt{InputQuery}, \texttt{Memory}, and \texttt{Output}, denoted as $l_i$, $l_m$, and $l_o$:
\begin{equation}
\begin{aligned}
\min_{\delta^s_d, C, l_i, l_m, l_o} \quad & T, \quad
\text{s.t.} \sum_{d \in D} \delta^s_d = 1, \quad \forall s \in S, \quad \delta^s_d \in \{0,1\}, \\
& \delta^s_d, C, l_i, l_m, l_o \text{ satisfy location constraints.}
\end{aligned}
\end{equation}
Any variable assignment that passes the location checking in Section \ref{sec:checking} satisfies the location constraints. This formulation scales to multi-device scenarios by treating a cluster of dense or dataflow devices as a single virtual device.

\noindent\textbf{Design Space and Search Method.}
With four stages and two device types, the placement variables $\delta^s_d$, $l_m$, $l_i$, and $l_o$ each have two choices (dense or dataflow device), and each communication operation in $C$ has three (move, copy, no-op). This yields $2^3 \times 3^3 \times 2^4 = 3456$ design points (further pruned by location constraints), making exhaustive search tractable; when user-defined custom stages expand the pipeline and cause exponential growth, the problem can be reformulated as a mixed-integer linear program (MILP)~\cite{bertsimas1998introduction} and solved near-optimally with standard solvers. With this early-stage exploration, HeteroLLM can propose a mapping of MPP stages to dense and dataflow devices and estimate the speedup over homogeneous systems, even for emerging hardware, to assess whether fine-grained disaggregation is worthwhile; we illustrate the estimated speedups for Rubin GPU + Groq 3 LPU and Trainium 2 + Cerebras WSE-3 systems in Table~\ref{tab:emerging_mapping}.

\subsection{Combining Modeling and Profiling} \label{sec:comb}

The model only considers roofline analysis and operational intensity, but other sources of heterogeneity (Section~\ref{sec:intro}) depend heavily on device microarchitecture and kernel designs and are difficult to estimate analytically. Thus, as developers write kernels based on the early-stage strategy, HeteroLLM iteratively refines the strategy by combining performance models with real-system profiling. We adopt this progressive workflow because development effort differs substantially across devices: a GPU kernel can be compiled and tested in seconds, whereas compiling kernels for FPGAs, NPUs, and other emerging hardware usually takes hours to days. Because of this long turnaround time, HeteroLLM compares modeled and profiled device latencies when available to make cautious accelerate-or-not decisions before investing in accelerator kernel design.

Figure~\ref{fig:dse} presents an example for DSA on the GPU-FPGA system. In the first iteration, the model favors a GPU-only deployment for its high HBM bandwidth and compute throughput, so developers implement all four stages on the GPU. In the second iteration, with FPGA models and real-system profiling of the GPU kernels, HeteroLLM finds that the GPU misses the modeled performance due to low effective memory bandwidth and computational resource utilization, and moves \texttt{ComputeRel} (inner-product scoring) and \texttt{Retrieval} (top-$k$ selection) to the FPGA. Profiling the two FPGA kernels confirms this mapping in the next iteration, and the exploration converges, requiring only two FPGA kernels to reach the optimal design. Finally, HeteroLLM explores fusing adjacent stages on the same device (\texttt{ComputeRel} and \texttt{Retrieval} in the example) by combining their roofline models to estimate performance gain and generating a fused template for developers, yielding an additional $4\,\mu$s latency reduction. On GPU-FPGA systems (Section~\ref{sec:eval}), this iterative refinement eliminates 50\%--75\% of unnecessary, time-consuming FPGA stage designs, significantly accelerating MPP development.

\section{Runtime Scheduling}
\label{sec:runtime}

The explorer may discover different optimal mappings for different user requests and system conditions, which imply different computational properties; for example, a larger batch size can increase the data reuse of linear projections. HeteroLLM thus dynamically switches stage and data mappings based on the incoming user request and the dynamic nature of sequence generation (e.g., a growing KV cache). Whenever developers evaluate new kernels with the modeling-and-profiling flow, the resulting optimal strategies are saved as configuration files that map hardware configurations and input environments to stage-to-device mappings and the required cross-device data transfers. Ranges of sequence lengths and batch sizes with the same computational properties share one entry in the \textit{dispatch strategy database}.

\begin{table*}[t]
  \centering
  \footnotesize
  \caption{Optimal operation and data mappings for LLM inference methods, constructed and explored by HeteroLLM (inf.: inference, freq.: frequency, embed.: embeddings).}
  \label{tab:mapping}
  \setlength{\tabcolsep}{3.5pt}
  \begin{tabular}{l l l l >{\raggedright\arraybackslash}p{86pt} >{\raggedright\arraybackslash}p{89pt}}
    \toprule
    \textbf{Workload} & \textbf{Ops on GPU} & \textbf{Ops on FPGA} & \textbf{Data on GPU} & \textbf{Data on FPGA} & \textbf{GPU-FPGA Comm. Data} \\
    \midrule
    Single-stage RAG & LLM inf. & BM25 score and top-$k$ & LLM weights & word freq. \& partial score & query token, top-$k$ IDs \\
    2-Stage RAG & Reranker, LLM inf. & BM25 score and top-$k$ & LLM, reranker weights & word freq. \& partial score & query token, top-$k$ IDs \\
    \midrule
    DSA ($L < 512K$) & Linear, RoPE, MLA & lightweight indexer & weights, latent embed. & key indexing vectors & top-$k$ IDs, projected query \\
    DSA ($L \ge 512K$) & all operations & -- & all data & -- & -- \\
    LServe ($L < 1M$) & block-sparse attention & max reduction, top-$k$ & weights, KV cache & per-page min/max embed. & top-$k$ IDs, raw query \\
    LServe ($L \ge 1M$) & all operations & -- & all data & -- & -- \\
    SeerAttention-R & Linear, Pooling & dot-prod. score, top-$k$ & weights, KV cache & compressed key embed. & top-$k$ IDs, projected query \\
    \midrule
    MemAgent & LLM Prefilling & LLM Decoding & LLM weights & LLM weights, KV cache & KV cache, first token ID \\
    HMT/Titans & LLM Prefilling & Linear, cross-attention & LLM weights, KV cache & cross-attention weights, memory vectors & query, memory, and retrieved vectors \\
    \bottomrule
  \end{tabular}
\end{table*}

\begin{table}[t]
\centering
\scriptsize
\caption{Mapping of Engram onto Trainium engines (TE/VE/SE: Tensor/Vector/Scalar engines).}
\label{tab:trn_mapping}
\setlength{\tabcolsep}{4pt}
\begin{tabular}{l l}
\toprule
\textbf{Stage} & \textbf{Engram} \\
\midrule
Prepare   & n-gram windows; table in HBM (DMA) \\
Relevancy & 64-bit n-gram hash (GPSIMD) \\
Retrieval & hit list (GPSIMD), gather (DMA) \\
Apply     & gate, attention GEMM (TE, VE, SE) \\
\bottomrule
\end{tabular}
\end{table}

For each incoming user request, the hardware and input-environment detector captures the current system and request parameters and retrieves a matching strategy from the dispatch strategy database. Strategy retrieval is not needed for every MPP launch if the input environment is predictable. For example, in sparse-attention decoding, each MPP execution increases the sequence length by one while the batch size remains fixed, so the runtime records when the optimal mapping changes and switches accordingly. Once a strategy is selected, the runtime updates the device assignment and data location of each stage and enables \texttt{copy} or \texttt{move} operations when needed for the input and output arguments, then prepares device-specific execution contexts and initializes the pipeline for execution using the unified runtime interface.

\section{Evaluation}
\label{sec:eval}

\subsection{Experiment Setup}
\label{sec:setup}

\noindent \textbf{Hardware and tools.} We evaluate three systems: (1) an AMD Instinct MI210 GPU (6 nm, 64~GB HBM, 1.6~TB/s) and an AMD Alveo U55C FPGA (16 nm, 16~GB HBM, 460~GB/s; 43~MB on-chip SRAM, 32~TB/s) connected by PCIe Gen 4 on an AMD EPYC 7v12 host, the same setting as \cite{he2026understand}; to avoid copying data through system DRAM, we enable the U55C's peer-to-peer (P2P) mode, use XRT to allocate buffers allowing direct host-CPU access to U55C HBM, and register these P2P buffers via the CPU for direct access from the GPU; (2) AWS EC2 \texttt{g6e.4xlarge} (NVIDIA L40S GPU) and \texttt{f2.6xlarge} (AWS-customized AMD FPGA) instances connected by the Elastic Network Adapter (ENA) \cite{barr2016ena}; and (3)
AWS Trainium 3, a heterogeneous ASIC whose
NeuronCores pair dense engines (Tensor, Vector, and Scalar) with a GPSIMD engine of eight general-purpose cores on a shared SBUF \cite{aws_trainium2_arch}. Kernels are written with ROCm libraries and custom HIP kernels \cite{rocm_libraries_github} for AMD GPUs, CUDA for NVIDIA GPUs, Vitis HLS with TAPA~\cite{guo2023tapa} and AutoBridge~\cite{guo2021autobridge} for FPGAs, and the Neuron Kernel Interface (NKI)~\cite{aws_nki} with custom C++ GPSIMD operators~\cite{he2026exploiting} for Trainium.

\noindent \textbf{Workloads.}
We select ten long-context and long-document LLM inference workloads spanning three categories:
\begin{itemize}[wide=0pt]
    \item \textit{\textbf{RAG}} includes single-stage RAG, such as DRAGIN~\cite{su2024dragin}, FLARE~\cite{jiang2023active}, and FS-RAG~\cite{trivedi2023interleaving}, which employ a lexical retriever to select relevant documents from a database and augment the prompt, differing in their retrieval trigger heuristics (DRAGIN initiates retrieval based on token-level attention scores, FLARE uses cross-entropy loss/generation confidence, and FS-RAG retrieves for every generated sentence), as well as two-stage RAG~\cite{moreira2024enhancing}, which adds a transformer reranker to refine the top-$k$ candidates produced by the lexical retriever.
    \item \textit{\textbf{Sparse Attention}} includes DSA~\cite{liu2025deepseek} (introduced in Section~\ref{sec:mpp}), which performs sparse MLA via a lightweight indexer; LServe~\cite{yang2025lserve}, which organizes tokens into logical and physical pages and uses per-page minimum and maximum vectors as indexing vectors for block-sparse attention; and SeerAttention-R~\cite{gao2025seerattention}, which uses linear projection and pooling layers to generate indexing vectors with top-$k$ or threshold heuristics.
    \item \textit{\textbf{Recurrent Models}} include MemAgent~\cite{yu2025memagent}, which generates textual memory for each segment using a special token and passes it to the next segment, and Memory-as-Context methods, including HMT~\cite{he2025hmt} and Titans~\cite{behrouz2024titans}, which generate memory as embeddings via a soft prompt and project the next segment as a query for cross-attention to search relevant memory.
\end{itemize}
On Trainium, we further port the Engram n-gram memory block~\cite{cheng2026engram} of DeepSeek-V4.1-Flash~\cite{deepseek2026v41flash}.

\noindent \textbf{Baseline and Metrics.}
We report the end-to-end speedup relative to the GPU-centric baseline and to the manual deployment in \cite{he2026understand}. For the AMD GPU, we convert the existing optimized kernels to HIP kernels using HIPIFY \cite{hipify_rocm}. We also measure energy efficiency in joules per request or joules per token, evaluated over document counts for RAG and sequence lengths for the other methods.
On Trainium, the baseline is the hand-optimized NKI kernel of Engram in vLLM Neuron, measured with \texttt{neuron-explorer}.

\subsection{Deployment and Integration Efforts}

\begin{figure}[t]
  \centering
  \includegraphics[width=0.95\linewidth]{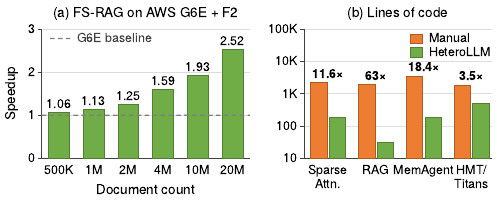}
  \caption{(a) End-to-end speedup of FS-RAG \cite{trivedi2023interleaving} deployed on AWS F2 and G6E (L40S GPU) instances connected by ENA over the GPU-centric baseline. (b) Lines of code of the manual GPU-FPGA deployment \cite{he2026understand} and HeteroLLM, with the reduction above each pair.}
  \label{fig:aws_loc}
\end{figure}

Figure~\ref{fig:aws_loc}(b) shows a $3.5\!\sim\!63\times$ reduction in lines of code (LoC) for HeteroLLM compared with prior manual deployment \cite{he2026understand}. The Pythonic deployment interface simplifies the previously complex kernel preparation, launching, and cross-device communication into three lines of code, eliminating much of the effort required to coordinate multiple device runtimes. Moreover, each method can use optimized functions from the HeteroLLM kernel library to compose the pipeline instead of writing all kernel code from scratch. For integration, a method deployed with HeteroLLM enters a serving framework through the PyTorch wrapper in Figure~\ref{fig:hm_vllm}, and the same wrapper is reused across methods by changing the pipeline instance passed to \texttt{load}. The modeling-guided exploration further eliminates 50\%--75\% of the unnecessary FPGA stage designs (Section~\ref{sec:comb}): at 8 hours per FPGA design, a manual design that traverses all mappings takes about 32 hours for the four stages, whereas HeteroLLM implements only the one or two stages mapped to the FPGA ($8\!\sim\!16$ hours).

\subsection{Optimal Mapping on Heterogeneous Systems}
\label{sec:opt_mapping}

Table~\ref{tab:mapping} shows the optimal operation and data mappings and the required cross-device communication explored by HeteroLLM for each method. From these results, we observe a common strategy: dense, regular tensor operations (such as LLM prefilling, reranking, linear projections, and block-sparse attention) benefit from the GPU's rich computational resources and stay on the GPU, while irregular, memory-bound, and data-dependent computations (such as LLM decoding, BM25 scoring, long-context dot-product scoring, max reduction, and top-$k$ selection) suffer from irregular access patterns and limited data reuse on GPUs and are offloaded to customized FPGA pipelines with high effective memory bandwidth and large on-chip buffers. Correspondingly, HeteroLLM's data mapping promotes locality: large data structures such as the KV cache and indexing vectors are placed next to the device that uses them to avoid high-volume cross-device communication. The mapping is also dynamic: for DSA and LServe, GPU-FPGA disaggregation is beneficial only below a sequence-length threshold; as larger indexing structures and their communication begin to dominate at very long sequences, HeteroLLM dynamically switches back to GPU-centric execution for DSA beyond 512K tokens and for LServe beyond 1M tokens, ensuring that no method falls below the GPU-centric baseline.

The same strategy applies to heterogeneous ASICs such as Trainium (Table~\ref{tab:trn_mapping}), where the Tensor, Vector, and Scalar engines act as the dense units and the GPSIMD engine as the dataflow unit:
for Engram, the gate and attention stay on the dense engines, while 64-bit n-gram hashing and gathering list construction run on the GPSIMD engine.

\subsection{GPU-FPGA Systems}
\label{sec:speedup}

\begin{figure*}[t]
  \centering
  \includegraphics[width=\textwidth]{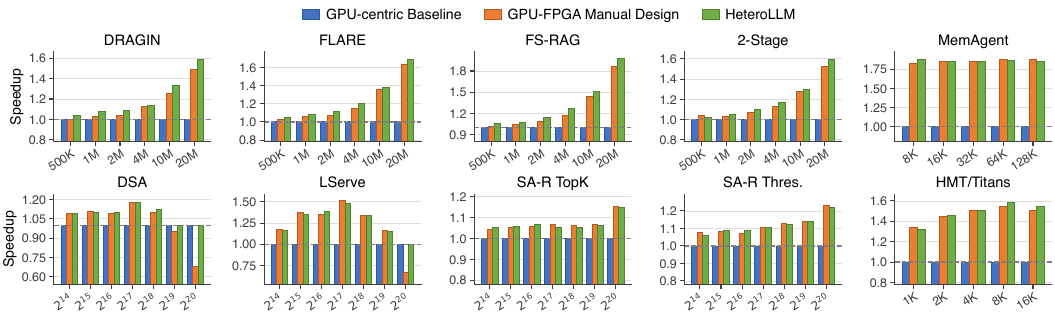}
  \caption{End-to-end speedup of HeteroLLM over the GPU-centric baseline and a manually optimized GPU-FPGA deployment~\cite{he2026understand} across all ten workloads in single-batch inference. The horizontal axis represents document counts for RAG and sequence length for the remaining methods. HeteroLLM matches or exceeds the manual deployment via precomputed TF-IDF BM25 kernels and runtime scheduling that switches back to GPU-centric execution at long sequences for DSA ($\ge 512\text{K}$) and LServe ($\ge 1\text{M}$).}
  \label{fig:speedup_detail}
\end{figure*}

\begin{figure*}[t]
  \centering
  \includegraphics[width=\textwidth]{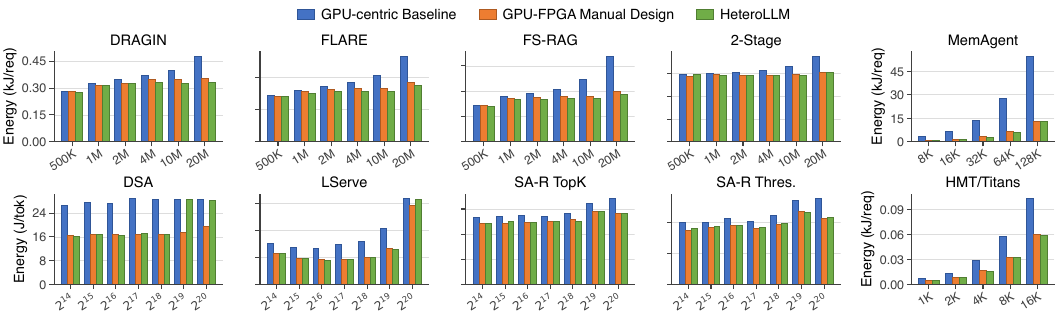}
  \caption{Energy efficiency in joules per request (kJ/req) or per token (J/tok) for the GPU-centric baseline, manually optimized GPU-FPGA deployment~\cite{he2026understand}, and HeteroLLM. GPU-FPGA disaggregation substantially reduces energy for MemAgent because the FPGA consumes roughly half the power of the GPU during decoding for memory generation.}
  \label{fig:energy_detail}
\end{figure*}

Figures~\ref{fig:speedup_detail} and \ref{fig:energy_detail} show that HeteroLLM consistently improves both performance and energy efficiency over the GPU-centric baseline across all ten RAG, sparse attention, and recurrent memory-oriented workloads, achieving geomean speedups of $1.23\times$ for RAG, $1.13\times$ for sparse attention, and $1.66\times$ for recurrent models, and geomean energy reductions of $1.17\times$, $1.27\times$, and $2.70\times$, respectively. GPU-FPGA systems achieve particularly large energy reductions for MemAgent (up to $4.38\times$, geomean $4.34\times$) since FPGAs consume only half as much power as GPUs during LLM decoding for memory generation. Note that the U55C uses an older 16 nm process technology, and more recent FPGAs such as the AMD V80 at 7 nm could achieve even better performance.

HeteroLLM matches or outperforms the manual deployment in~\cite{he2026understand}, achieving a 3\% further speedup on average despite requiring far less code. For RAG, the gain comes from using precomputed term frequency and inverse document frequency in BM25 score computation. For sparse attention, as shown in Figure~\ref{fig:speedup_detail}, the fixed manual mapping of DSA and LServe degrades below the GPU-centric baseline at long sequences, whereas HeteroLLM's dynamic fallback (Section~\ref{sec:opt_mapping}) avoids this slowdown. At those crossover sequence lengths (Figure~\ref{fig:energy_detail}), HeteroLLM incurs higher energy than the manual design because its explorer prioritizes latency optimization over energy efficiency.

\subsection{AWS Multi-node Systems and Trainium}
\label{sec:generalize}

\begin{figure}[t]
  \centering
  \includegraphics[width=0.92\linewidth]{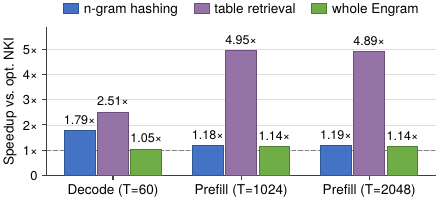}
  \caption{Speedup of custom GPSIMD operators~\cite{he2026exploiting} for Engram in DeepSeek-V4.1-Flash on AWS Trainium 3 over the optimized kernel.}
  \label{fig:trainium}
\end{figure}

HeteroLLM is also applicable to other heterogeneous platforms beyond the PCIe-connected GPU-FPGA system targeted by the manual deployment \cite{he2026understand}. For looser integration over Ethernet, Figure~\ref{fig:aws_loc}(a) shows the speedup of disaggregated FS-RAG on the multi-instance F2 (AMD FPGA) + G6E (NVIDIA L40S) system. Even with 0.5 ms of TCP overhead, we still achieve up to $2.5\times$ speedup because the end-to-end latency is on the order of hundreds of milliseconds and the F2 instance achieves superior speedup in indexing and vector search.

For tighter integration, on AWS Trainium~\cite{he2026exploiting}, GPSIMD can perform irregular hashing and gathering-list construction faster than the vector and scalar engines. For Engram, GPSIMD operators speed up hashing by $1.79\times$ at decode, retrieval by up to $4.95\times$, and the whole module by up to $1.14\times$ over the optimized kernel (Figure~\ref{fig:trainium}).

\subsection{Discussion: Scaling to Batch Inference and Emerging Hardware}
\label{sec:discussion}

\noindent\textbf{Batch Size Scaling.}
In cloud LLM serving, batch inference efficiency is critical. Consistent with per-method batch-scaling trends~\cite{he2026understand}, scaling the batch size to 32 increases the speedup for sparse attention (e.g., LServe from $1.21\times$ to $1.86\times$) and RAG (e.g., FLARE from $1.20\times$ to $2.35\times$). Batching primarily benefits dense GPU kernels (e.g., linear projections and FFNs) through improved compute and weight reuse, whereas offloaded sparse scoring, retrieval, and BM25 operations remain input-dependent and cannot be shared across samples; consequently, the irregular, memory-bound stages consume a larger fraction of end-to-end latency, amplifying the speedup of FPGA offloading. Conversely, recurrent methods (HMT/Titans and MemAgent) share model weights across requests in a batch on the GPU, making GPU-centric batching faster; HeteroLLM's runtime detects this regime change and automatically switches to a GPU-centric deployment at large batch sizes.

\noindent\textbf{Device Scaling.}
GPU-FPGA disaggregation continues to deliver non-trivial benefits even when paired with newer-generation GPUs such as the NVIDIA H100, for two reasons. First, for workloads whose GPU baselines already offload parts of computation to CPUs, such as BM25 lexical scoring in RAG, faster GPUs shrink the GPU portion and widen the relative CPU bottleneck, making FPGA acceleration even more impactful. Second, for irregular memory-bound operators such as radix-sort-based top-$k$ selection, GPUs remain constrained by irregular memory accesses and on-chip scratchpad capacity for histogram construction, whereas modern FPGAs such as the AMD V80 provide 92~MB of on-chip scratchpad, exceeding that of the H100.

\begin{table}[t]
\centering
\scriptsize
\caption{Explored optimal mappings and estimated speedups of emerging disaggregated systems (Rubin GPU~\cite{nvidia_rubin_blog_2026} + Groq 3 LPU~\cite{nvidia_groq3_lpx_blog_2026} $\times 8$; Trainium 2~\cite{aws_trn2_instances_2025} $\times 16$ + WSE-3~\cite{cerebras_wse3_press_2024}) over homogeneous dense devices for DSA. Prep, Comp, Ret, and Apply denote the four MPP stages in Section~\ref{sec:pm}.}
\label{tab:emerging_mapping}
\setlength{\tabcolsep}{2.5pt}
\begin{tabular}{@{}l l c c c c c c c@{}}
\toprule
 & & \multicolumn{4}{c}{\textbf{Mapping}} & \multicolumn{3}{c}{\textbf{Speedup vs. Seq. Len.}} \\
\cmidrule(lr){3-6}\cmidrule(l){7-9}
\textbf{Dense} & \textbf{Dataflow} & \textbf{Prep} & \textbf{Comp} & \textbf{Ret} & \textbf{Apply} & \textbf{256K} & \textbf{512K} & \textbf{1M} \\
\midrule
Rubin GPU   & Groq 3 & Dense & DF & DF & Dense & $4.0\times$ & $4.7\times$ & $1.6\times$ \\
Trainium 2  & WSE-3  & Dense & DF & DF & Dense & $2.6\times$ & $4.7\times$ & $8.8\times$ \\
\bottomrule
\end{tabular}
\end{table}

\noindent\textbf{Emerging Disaggregated Architectures.}
Beyond GPU-FPGA and Trainium systems, we apply HeteroLLM's MPP abstraction and modeling-guided explorer to estimate latency improvements on emerging large-scale disaggregated platforms. Table~\ref{tab:emerging_mapping} reports the optimal mappings and projected speedups for DSA on Rubin GPU + Groq 3 LPU ($\times 8$) and Trainium 2 ($\times 16$) + Cerebras WSE-3 systems. At long context lengths, the memory-bound lightweight indexer (\texttt{ComputeRel} and \texttt{Retrieval}) becomes the primary latency bottleneck, which is alleviated by the high on-chip SRAM capacity and bandwidth of LPUs and wafer-scale engines. Notably, the speedup divergence at 1M tokens stems directly from on-chip SRAM capacity: the linearly growing latent KV and key-indexing vectors overflow the eight Groq 3 LPUs' aggregate 4~GB SRAM between 512K and 1M tokens and spill to off-chip memory, reducing speedup from $4.7\times$ to $1.6\times$, whereas the WSE-3's 44~GB on-wafer SRAM keeps these structures on-chip at 1M tokens and allows speedup to keep rising to $8.8\times$.

\section{Conclusion}

We present HeteroLLM, a framework for fine-grained disaggregated LLM inference on heterogeneous systems with dense and dataflow units. It unifies computation and data mapping via a four-stage memory-processing pipeline, derives deployment strategies through modeling and profiling, and enables adaptive runtime scheduling. Compared with manual designs, HeteroLLM requires $3.5\!\sim\!63\times$ fewer lines of code, can integrate into existing serving frameworks through a Pythonic deployment interface, and maintains or improves the end-to-end speed by 3\% on average. It also generalizes across various heterogeneous systems under three levels of interconnectivity, with $1.13\!\sim\!1.66\times$ speedups over GPU-centric baselines on the GPU-FPGA system, up to $2.5\times$ on the AWS G6E+F2 multi-node system,
and up to $1.14\times$ module speedup on AWS Trainium.
As GPUs increasingly pair with emerging accelerators, HeteroLLM's abstraction and automation offer a general path toward efficient LLM inference deployment across this growing hardware landscape.

\bibliographystyle{IEEEtran}
\bibliography{sample-base}

\end{document}